\documentclass[journal]{IEEEtran}

\usepackage[T1]{fontenc}
\usepackage{amsmath}
\usepackage{amssymb}
\usepackage{graphicx}
\usepackage{booktabs}
\usepackage{array}
\usepackage{tabularx}
\usepackage{cite}
\usepackage{url}
\usepackage[hidelinks]{hyperref}

\newtheorem{definition}{Definition}
\newtheorem{proposition}{Proposition}
\newtheorem{theorem}{Theorem}
\newtheorem{corollary}{Corollary}
\newtheorem{lemma}{Lemma}

\newcommand{\Copt}{C_{\mathrm{opt}}}
\newcommand{\Ckn}{C_{\mathrm{known}}}
\newcommand{\CAI}{C_{\mathrm{AI}}}
\newcommand{\AAI}{\mathcal{A}_{\mathrm{AI}}}
\newcommand{\Adv}{\mathrm{Adv}}
\newcommand{\Mod}{\mathbb{M}}
\newcommand{\Bd}{B_{\mathrm{d}}}
\newcommand{\Be}{B_{\mathrm{e}}}
\newcommand{\doi}[1]{\href{https://doi.org/#1}{doi:\,\nolinkurl{#1}}}

\newcolumntype{L}{>{\raggedright\arraybackslash}X}

\begin{document}
\bstctlcite{IEEEexample:BSTcontrol}

\title{Post-AI Cryptography: Is Cryptographic Security Ready for AI-Driven Cryptanalysis?}

\author{Ali~Mohammadi~Ruzbahani, Abbas~Yazdinejad, and~Hadis~Karimipour%
\thanks{A.~Mohammadi~Ruzbahani and H.~Karimipour are with the Smart Cyber-Physical Systems (SCPS) Lab, Department of Electrical and Software Engineering, University of Calgary, AB, Canada (e-mail: \href{mailto:ali.mohammadiruzbaha@ucalgary.ca}{ali.mohammadiruzbaha@ucalgary.ca}; \href{mailto:hadis.karimipour@ucalgary.ca}{hadis.karimipour@ucalgary.ca}).}%
\thanks{A.~Yazdinejad is the Director of the Decentralized Cybersecurity \& Artificial Intelligence Lab (DCAILab), Department of Computer Science, University of Regina, SK, Canada (e-mail: \href{mailto:Abbas.Yazdinejad@uregina.ca}{Abbas.Yazdinejad@uregina.ca}).}%
}

\markboth{}{Mohammadi Ruzbahani \MakeLowercase{\textit{et al.}}: Post-AI Cryptography}
\maketitle

\begin{abstract}
Advances in artificial intelligence affect both the cost of cryptanalytic attacks and the process of discovering them. In 2026, research with frontier language models led to the withdrawal of a lattice signature candidate from the NIST process, improved an attack on seven-round AES-128, and produced quasi-polynomial quantum algorithms for small-rank module lattices over power-of-two cyclotomic rings. None of them threatens a deployed standard, yet together they show that security parameters are calibrated against the best known attacks while the rate at which better attacks are found is no longer constant. We propose Post-AI Cryptography, a research paradigm for the design, evaluation, and lifecycle management of cryptographic systems under adversaries that use AI to discover, optimize, and operationalize cryptanalytic methods, built around three concepts. The cryptanalytic discovery gap, measured in bits, separates the best known attack from the best possible one; certifying a bound on it that implies superpolynomial key-recovery hardness would separate P from NP. The confidence premium, a difference of probabilities, is the protection owed only to attacks not yet found; any discovery mechanism that is complete in the limit erodes it, while residual risk stays capped by the defender's uncertainty about true hardness. The discovery-aware security level states in bits what holds over a protection horizon when AI may speed up discovery, enlarge individual improvements, or open new lines of attack, with tail bounds and a sensitivity analysis based on historical jumps. We also formalize an AI-augmented adversary, derive five design principles, and outline a research agenda.
\end{abstract}

\begin{IEEEkeywords}
Artificial intelligence, cryptanalysis, post-AI cryptography,
post-quantum cryptography, cryptographic security,
cryptographic hardness assumptions, AI-assisted cryptanalysis,
cryptographic risk assessment.
\end{IEEEkeywords}

\section{Introduction}
\label{sec:intro}
\IEEEPARstart{T}{he} security of a deployed cryptosystem rests on two foundations that are seldom told apart. One is a hardness assumption, a mathematical statement that some problem admits no efficient algorithm. The other is the confidence the community places in that assumption, and this confidence is inferred almost entirely from the failure of sustained expert effort to find a good attack. Concrete parameters are chosen on the basis of the second foundation. A parameter set is said to offer 128-bit security when the best \emph{known} attack costs about $2^{128}$ operations, and the qualifier carries much of the weight. The inference has served well because cryptanalytic discovery has been slow and human-paced, so that a decade of public scrutiny without a significant attack was strong evidence that none was close.

In 2026 this premise came under strain. In July, researchers working with a frontier language model in an agentic research loop found a key-recovery reduction against HAWK, a lattice signature scheme then in the third round of the NIST process for additional signatures, and the designers withdrew the scheme the next day~\cite{anthropic2026blog,straznickas2026hawk}.\footnote{NIST records the withdrawal, dated July 29, 2026, in its announcement of the third-round candidates, \url{https://www.nist.gov/news-events/news/2026/05/nine-candidates-advance-third-round-additional-digital-signatures-pqc}.} The same campaign improved, at unchanged data complexity, a meet-in-the-middle attack on seven-round AES-128 that had stood since 2013~\cite{nasr2026aes}. In November, Anthropic released four papers whose results were discovered by an internal research model and whose main theorems were machine-checked in the Lean~4 proof assistant; the lead paper gives quasi-polynomial quantum algorithms for module lattices of small rank over power-of-two cyclotomic rings, the algebraic setting of ML-KEM and ML-DSA~\cite{anthropic2026galactic,anthropic2026formal}. None of these results breaks a deployed standard, and the lattice algorithms are galactic at standardized parameters~\cite{cirg2026}. Their significance lies in the research process behind them, since in each case the central idea of the attack came from a machine.

Existing frameworks have little to say about this development, for different reasons. Provable security quantifies over all efficient adversaries, so a reduction that holds against every probabilistic polynomial-time algorithm already covers any algorithm an AI system could produce. Post-quantum cryptography (PQC) enlarges the adversary's computational model to include quantum computers~\cite{shor1997polynomial} and has delivered standards such as ML-KEM~\cite{nist2024fips203}. In neither framework is there a variable for the rate at which the community learns what the best attack is, even though parameter selection and migration schedules depend on that rate, as does the choice of which assumptions to standardize in the first place. When discovery speeds up, the distance between what an attack is believed to cost and what it could cost shrinks faster than evaluation processes were designed to notice, and an analysis that conditions on the current state of the art cannot see the shrinkage at all.

We argue that the right response is a discovery-aware paradigm, which we call \emph{Post-AI Cryptography}. Its central move is to treat the state of cryptanalytic knowledge as a quantity with its own dynamics and to make the rate of discovery an explicit parameter in how cryptosystems are designed and maintained. Because the paradigm keeps hardness and confidence in hardness apart, every valid security proof remains intact, and the part of a security claim that depends on discovery being slow becomes something that can be measured. Treating discovery as a resource of the adversary also gives definite content to the loose notion of an AI-powered attacker, and it leads to principles that standards bodies can calibrate and test. In short, where Post-Quantum Cryptography asks what happens when machines become more powerful at computation, Post-AI Cryptography asks what happens when machines become more powerful at discovering mathematics.

This paper makes the following contributions.
\begin{itemize}
\item We define Post-AI Cryptography, distinguish three levels of AI-enabled cryptanalytic capability, and relate the paradigm to earlier informal uses of the term and to PQC, which it complements (Section~\ref{sec:define}).
\item We introduce the cryptanalytic discovery gap, the distance in bits between the known and the optimal attack cost, prove that it is monotone in time and that reductions transfer it between problems, and show that certifying an upper bound on it strong enough to imply superpolynomial key-recovery hardness would separate P from NP (Section~\ref{sec:gapdef}).
\item We define the confidence premium, a difference of probabilities that measures the protection owed only to attacks not yet having been found. After separating the availability of a within-budget attack from its execution and success, we prove that any discovery mechanism that is complete in the limit turns this premium into realized risk, and that the residual risk stays below an epistemic ceiling which faster discovery cannot raise (Section~\ref{sec:dynamics}).
\item We derive a discovery-aware security level, measured in bits and attached to a protection horizon and a confidence level, from a compound Poisson model that treats acceleration, amplification, and exploration separately. The analysis gives closed-form tail bounds, a lower bound for structural breaks, bounds that hold without independence, and protection horizons that shrink in inverse proportion to acceleration, and we examine the model against historical jumps with a sensitivity analysis over jump laws (Sections~\ref{sec:dynamics} and~\ref{sec:sensitivity}).
\item We formalize the AI-augmented adversary $\AAI=(\mathcal{M},\mathcal{K},\mathcal{T},\mathcal{R},\mathcal{B},\mathcal{F})$ and show that it coincides with the standard adversary asymptotically while separating discovery cost from execution cost, so that its realized attack cost lies between the known and the optimal attack (Section~\ref{sec:adversary}).
\item We propose five design principles with formal support, among them a common-cause limit on what hybrid constructions can achieve and an effort-aware rule for reading negative cryptanalytic results, and we derive from them an evaluation framework, implications for standards, and a research agenda (Sections~\ref{sec:principles}--\ref{sec:call}).
\end{itemize}

\section{The Evolution of Cryptographic Adversaries}
\label{sec:evolution}
Security definitions in cryptography are statements about a fixed class of adversaries, and that class has been redrawn several times. The computational approach bounded the adversary by running time and replaced perfect secrecy with indistinguishability against efficient algorithms, and concrete security later translated asymptotic statements into bit-security levels for fixed parameters. Even within this classical frame the answer can turn on what looks like a technicality. Bernstein and Lange showed that the standard definitions, which charge nothing for scheme-specific precomputation, admit attacks on AES-128, NIST P-256, DSA-3072, and RSA-3072 running in time considerably below $2^{128}$, although using them would cost far more than conventional attacks~\cite{bernstein2013nonuniform}. Quantum computation changed the model again: Shor's algorithms put factoring and discrete logarithms within reach of a sufficiently large quantum computer~\cite{shor1997polynomial}, and PQC rebuilt public-key cryptography on problems such as learning with errors (LWE)~\cite{regev2009lattices}, now standardized in ML-KEM~\cite{nist2024fips203}.

Alongside these changes of model runs a second history, in which the model stays fixed and knowledge moves. Barbulescu, Gaudry, Joux, and Thom\'e gave a heuristic quasi-polynomial algorithm for discrete logarithms in finite fields of small characteristic, a setting in which the best known algorithms had previously been subexponential~\cite{barbulescu2014heuristic}. Cramer, Ducas, Peikert, and Regev proved that short generators of principal ideals in prime-power cyclotomic rings can be recovered efficiently from arbitrary generators, which, combined with a quantum algorithm for the principal ideal problem, gives quantum polynomial-time attacks on proposals that relied on the hardness of that task~\cite{cramer2016recovering}. Beullens gave key-recovery attacks on Rainbow, then a finalist in the NIST process, that recover keys for the second-round level-1 parameters in about a weekend on a laptop~\cite{beullens2022breaking}, and Castryck and Decru gave an efficient classical key recovery for SIDH~\cite{castryck2023efficient}. All of these attacks were algorithms that the adversary model had admitted from the start. The community learned of them, and the cost that a security claim could honestly assert changed accordingly.

The epistemic standing of assumptions has long been debated. Naor classified assumptions by how hard it is to falsify them through a public challenge, should they turn out to be false~\cite{naor2003cryptographic}. Goldwasser and Kalai, following Naor, proposed a classification of their own and argued that cryptography should rely on hardness assumptions that are independent of the constructions built on them~\cite{goldwasser2016cryptographic}. Both proposals judge an assumption by how it can be tested and studied apart from the schemes that use it, and at the time there was little reason to ask what would happen if the amount of such testing per year grew by orders of magnitude.

Machine learning first entered cryptanalysis as a way to carry out attacks. Gohr trained neural distinguishers that improved key recovery on round-reduced Speck32/64~\cite{gohr2019improving}, and the SALSA line of work used transformers to recover sparse or binary LWE secrets~\cite{li2023salsapicante}, in both cases inside attack templates designed by people. In mathematics, meanwhile, AlphaTensor discovered matrix multiplication algorithms that improved on the best known for several sizes~\cite{fawzi2022discovering}, and FunSearch paired a language model with an automated evaluator to find new constructions in extremal combinatorics~\cite{romeraparedes2024mathematical}. The cryptanalytic results of 2026 bring the two lines together.

\section{Evidence of AI-Accelerated Cryptanalysis}
\label{sec:evidence}
What sets the results of 2026 apart from earlier machine-learning cryptanalysis is that the central idea in each came from an AI system. Table~\ref{tab:evidence} gives their quantitative effect; this section looks at how they were obtained and validated, since for a security evaluator the process carries about as much information as the outcome.

\begin{table}[!t]
\caption{AI-Discovered Cryptanalytic Results of 2026}
\label{tab:evidence}
\centering
\footnotesize
\begin{tabularx}{\columnwidth}{@{}>{\raggedright\arraybackslash}p{1.55cm}L>{\raggedright\arraybackslash}p{1.75cm}@{}}
\toprule
Target & Result & Status \\
\midrule
HAWK signatures~\cite{straznickas2026hawk} & Key recovery reduces to exact SVP in dimension $n/2+1$; HAWK-512 from $2^{150}$ to $2^{108}$ gates, HAWK-1024 from $2^{288}$ to $2^{182}$ & Withdrawn from NIST round~3 \\
AES-128, 7~rounds~\cite{nasr2026aes} & Time from $2^{99}$ to $2^{89.3}$--$2^{91.4}$ at $2^{105}$ chosen plaintexts & Full cipher unaffected \\
SpoC AEAD~\cite{fluri2026cryptanalysisbench} & Full 128-bit key recovery & Not standardized \\
KINDI KEM~\cite{fluri2026cryptanalysisbench} & Error in published CCA proof & Not standardized \\
Module lattices, small rank~\cite{anthropic2026galactic} & Quasi-polynomial quantum approximate SVP and search Module-LWE & Galactic for ML-KEM, ML-DSA \\
Unstructured lattices~\cite{anthropic2026formal} & Tighter worst-case to average-case reductions & Strengthens confidence \\
\bottomrule
\end{tabularx}
\end{table}

HAWK bases its security on the module lattice isomorphism problem over power-of-two cyclotomic fields~\cite{ducas2022hawk}. The attack of Straznickas and Weis uses the Galois involution $\zeta\mapsto-\zeta$, a symmetry distinct from the complex conjugation exploited by earlier cryptanalysis, and shows that the associated cocycle is a shortest vector of a public rank-$n$ lattice isometric, up to scaling, to a near-hypercubic lattice. Isomorphism techniques for that class then recover the cocycle, and from it the key, with calls to an exact SVP oracle in dimension only $n/2+1$~\cite{straznickas2026hawk}. A HAWK-256 key was recovered end to end in a few hours on a single server. Anthropic reports that the work used Claude Mythos Preview in an agentic harness with occasional human guidance, that finding, developing, and verifying the attack took about 60 hours, and that each result of the campaign cost roughly US\$100{,}000 in model usage~\cite{anthropic2026blog}.

The AES result starts from the attack of Derbez, Fouque, and Jean on seven rounds in the single-key setting. Nasr and Carlini observe that the S-box, an inversion in $\mathrm{GF}(2^8)$ followed by an affine map, admits a fingerprint invariant under the affine action of one guessed key byte~\cite{nasr2026aes}. This ``M\"obius bridge'' removes one of the nine key bytes the earlier attack must guess, a factor of 256 in key guesses, of which a net gain between $2^{7.6}$ and $2^{9.7}$ survives once the cost of evaluating the new fingerprint is included. The authors state that the improvements were discovered by a language model fully end to end. Because an attack of this cost cannot be run, its correctness rests on smaller-scale experiments. Anthropic reports that the idea emerged in about a week of model work, while validating it took several hundred hours of researcher time~\cite{anthropic2026blog}.

A broader picture comes from CryptanalysisBench, which comprises 191 tasks over six families of primitives drawn mainly from NIST competitions and gives credit only for an attack that wins against a challenger~\cite{fluri2026cryptanalysisbench}. Five frontier models broke between 65\% and 86\% of the first-tier schemes, those with known practical breaks, and the evaluation turned up two findings that its authors report as new, a key recovery on SpoC and a flaw in the security proof of KINDI. Since credit requires a working attack, the benchmark measures operationalization directly.

The November release is of another kind, consisting of asymptotic algorithms and reductions. Its lead paper gives quantum algorithms, quasi-polynomial in the rank over $\mathbb{Z}$, that sample discrete Gaussians of width $O(\sqrt{m})$ on the dual of any integral lattice of rank $m$, and uses them to approximate SVP, SIVP, and CVP within factors linear in the dimension for module lattices of polylogarithmic rank over power-of-two cyclotomic rings, and to solve random instances of search Module-LWE with short secret and error~\cite{anthropic2026galactic}. The running time is $n^{\mathrm{poly}(k)\log n}$ for rank $k$ and ring degree $n$~\cite{cirg2026}. At realistic sizes the algorithms are galactic: for rank 1024 a single run of one circuit in the decoder prepares about $2^{840}$ copies of a quantum class state, and for ML-KEM-512 some sampling instances have rank above $2^{10400}$. The Cryptography Incident Review Group (CIRG), several of whose members received the results two weeks in advance, judged that even $2^{1000}$ quantum operations would fall far short of the attack's cost at the smallest standardized parameters, and noted that the asymptotic speedup grows with the ring degree, which the standards fix at $n=256$~\cite{cirg2026}. Three companion papers push in the opposite direction by tightening worst-case to average-case reductions for unstructured lattices; approximate search SVP, for example, is shown to reduce classically to SIS and quantumly to LWE~\cite{anthropic2026formal}. Anthropic also reported finding no improvement in classical attacks on any mainstream lattice system, or in quantum attacks on unstructured ones, and the CIRG regarded these findings as ``meaningful evidence in support of the post-quantum security of mainstream unstructured-lattice systems''~\cite{cirg2026}. The main theorems of all four papers, together with the published results their proofs rely on, are formalized in Lean~4 using only the standard axioms of its logic.

These results suggest that discovery has become cheap relative to validation, since the binding constraint on the AES result was human verification and the lattice papers arrived with mechanized proofs. They also show that AI-driven discovery is informative in both directions, and every algorithm found lies inside the classical or quantum polynomial-time adversary model. What has changed is the speed and breadth with which admissible algorithms are searched, and existing evaluation practice has no measure for either.

\section{Defining Post-AI Cryptography}
\label{sec:define}
Earlier work has used the term or argued along similar lines. Lauter argued in 2024 that machine-learning attacks on lattice cryptography mean we live in a ``post-AI'' era as well as a post-quantum one~\cite{lauter2024postai}. A Cloud Security Alliance research note argued in October 2026 that AI-assisted cryptanalysis and quantum resource estimates are shortening the period over which organizations can rely on a hardness assumption, which it calls the assumption horizon, and recommended cryptographic inventories, algorithm agility, and hybrid deployment~\cite{csa2026horizon}. The Ethereum Foundation has adopted a post-quantum, post-AI posture in practice, proposing to replace elliptic-curve cryptography in its protocol with hash-based constructions and arguing that, in risk-management terms, it is prudent to move to weaker assumptions before AI improves further~\cite{wedderburn2026pqai}. These contributions identify the problem and argue for a response, but none defines the paradigm or quantifies how discovery acts on security, which is what this paper sets out to do. We propose the following definition.

\begin{definition}[Post-AI Cryptography]
Post-AI Cryptography is a research paradigm concerned with the design, evaluation, and lifecycle management of cryptographic systems under adversaries capable of using artificial intelligence to autonomously discover, optimize, and operationalize novel cryptanalytic methods.
\end{definition}

The three verbs in the definition refer to different capabilities. \emph{Discovery} is the production of a new structural idea or mathematical method, such as a previously unexploited Galois involution in a key lattice or an S-box invariant that removes a key guess. \emph{Optimization} lowers the cost of an existing attack family through better parameters, data structures, or cost accounting, without a new idea at its core; much of the measurable gain in the AES result lives at this level. \emph{Operationalization} turns a theoretical attack into one that runs on real instances, as in the end-to-end recovery of HAWK-256 keys and in benchmarks that reward only working attacks. The levels build on one another, and an adversary needs all three before a new idea becomes a break of a deployed system.

The prefix is meant as in ``post-quantum'': Post-AI Cryptography is cryptography for a world in which AI takes an active part in mathematical discovery, just as post-quantum cryptography is cryptography for a world in which quantum computation belongs to the threat model. The term does not refer to a period after AI or posit a new class of AI-resistant problems. The two paradigms are complementary, since PQC asks which problems remain hard for quantum adversaries, while Post-AI Cryptography asks how much confidence those answers deserve and how quickly the field can respond when they change. The November lattice results lie where the two meet: an AI-discovered quantum algorithm bearing on PQC assumptions, whose concrete cost was in turn estimated by cryptographers working with AI tools~\cite{cirg2026}.

Table~\ref{tab:paradigms} compares the three paradigms; its columns should be read as nested, since Post-AI Cryptography inherits the computational model of PQC, quantum adversary included, and adds the dynamics of discovery to it. The paradigm is also distinct from two neighboring areas, the use of cryptography to protect machine-learning systems and the use of AI to implement or audit cryptographic software, neither of which concerns the epistemic status of hardness assumptions.

\begin{table*}[!t]
\caption{Three Paradigms of Cryptographic Security}
\label{tab:paradigms}
\centering
\small
\begin{tabularx}{\textwidth}{@{}>{\raggedright\arraybackslash}p{3.0cm}LLL@{}}
\toprule
 & Classical & Post-Quantum & Post-AI (proposed) \\
\midrule
Adversary resources & CPU and GPU & Classical and quantum & Classical, quantum, and AI \\
Primary concern & Cost of executing attacks & Quantum speedup of attacks & Discovery of new algorithms \\
Basis of assessment & Computational hardness & Hardness against quantum adversaries & Computational hardness and discovery risk \\
Security evaluation & Conventional cryptanalysis & Classical and quantum cryptanalysis & Continuous evaluation by AI systems and experts \\
Validation cycle & Periodic review & Review and standardization & Continuous review and rapid response \\
Objective & Computational security & Quantum resistance & Discovery-aware resilience \\
\bottomrule
\end{tabularx}
\end{table*}

\section{The Cryptanalytic Discovery Gap}
\label{sec:gap}
This section defines the distance between what is known about attacking a scheme and what is possible, determines what can be proved about it, and models how it closes over time. The probabilistic tools we use, such as Chernoff bounds, Poisson thinning, and coupling, are classical; what is new is the set of quantities they are applied to.

\subsection{Definitions and Structural Properties}
\label{sec:gapdef}
Fix a computational model $\Mod$, for instance Boolean circuits or quantum circuits, with a cost $\mathrm{cost}(A)\in\mathbb{N}$ for each algorithm $A\in\Mod$; for circuits the cost is the gate count. Fix a scheme $\Pi$ at a concrete parameter set, a security game, and the advantage $\Adv_\Pi(A)\in[0,1]$. As usual in concrete security, an algorithm with positive advantage has normalized cost $c_\Pi(A)=\mathrm{cost}(A)/\Adv_\Pi(A)$, and $\log_2 c_\Pi(A)$ is its bit security. For each time $t$ let $\mathcal{S}(t)\subseteq\Mod$ be the state of the art, the attacks whose description and cost analysis are public and validated at time $t$. We assume that $\mathcal{S}(s)\subseteq\mathcal{S}(t)$ whenever $s\le t$, since published knowledge is not lost, and that $\mathcal{S}(0)$ contains a generic attack such as exhaustive key search.

\begin{definition}[Optimal and known attack cost]
The optimal attack cost of $\Pi$ in $\Mod$ and the known attack cost at time $t$ are
\begin{equation}
\Copt(\Pi)=\inf_{A\in\Mod}c_\Pi(A),\qquad \Ckn(\Pi,t)=\inf_{A\in\mathcal{S}(t)}c_\Pi(A),
\end{equation}
where both infima range over algorithms of positive advantage.
\end{definition}

\begin{definition}[Cryptanalytic discovery gap]
The cryptanalytic discovery gap of $\Pi$ at time $t$ is
\begin{equation}
G_\Pi(t)=\log_2\frac{\Ckn(\Pi,t)}{\Copt(\Pi)}.
\end{equation}
\end{definition}

We write $\kappa^\ast=\log_2\Copt(\Pi)$ for the true security of $\Pi$ in $\Mod$ and $\kappa(t)=\log_2\Ckn(\Pi,t)$ for its claimed security.

\begin{proposition}\label{prop:basic}
For every scheme $\Pi$ and model $\Mod$: (i) $0\le G_\Pi(t)<\infty$; (ii) $G_\Pi(t)$ is non-increasing in $t$; (iii) $\kappa(t)=\kappa^\ast+G_\Pi(t)$; (iv) if $\Mod$ is a circuit model over a finite gate set, the infimum defining $\Copt(\Pi)$ is attained.
\end{proposition}

\begin{IEEEproof}
Since $\mathcal{S}(t)\subseteq\Mod$, an infimum over the smaller set is at least the infimum over the larger one, so $\Ckn(\Pi,t)\ge\Copt(\Pi)$. Also, $\Copt(\Pi)\ge1$ because costs are at least one and advantages at most one, and $\Ckn(\Pi,t)<\infty$ because $\mathcal{S}(t)\supseteq\mathcal{S}(0)$ contains a generic attack of positive advantage. This proves (i), and (iii) restates the definition. Monotonicity of $\mathcal{S}(t)$ makes $\Ckn(\Pi,t)$ non-increasing, which gives (ii). For (iv), let $A_0\in\mathcal{S}(0)$ have normalized cost $s_0$. Any circuit $A$ with $c_\Pi(A)\le s_0$ has size $\mathrm{cost}(A)\le c_\Pi(A)\le s_0$, and only finitely many circuits have size at most $s_0$. The infimum is therefore a minimum over a finite set that contains $A_0$.
\end{IEEEproof}

\begin{figure}[!t]
\centering
\includegraphics[width=\columnwidth]{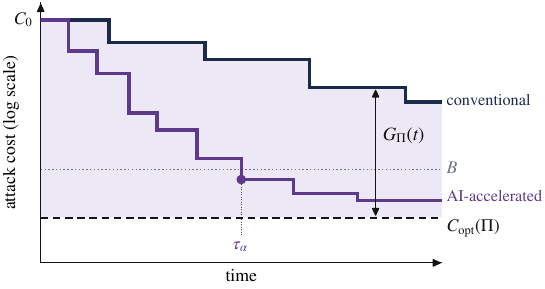}
\caption{The cryptanalytic discovery gap (conceptual, not to scale).}
\label{fig:gap}
\end{figure}

Identity (iii) writes claimed security as the sum of true security, which no discovery can change, and the gap, which discovery can erode (Fig.~\ref{fig:gap}). A discovery can be important without moving the gap at a fixed parameter set: the November algorithms lower the asymptotic cost of attacking module lattices yet leave $\Ckn$ for ML-KEM-512 unchanged, because earlier attacks remain cheaper there, whereas the HAWK reduction lowered the known cost at every parameter set. The gap is also relative to $\Mod$, so the classical and quantum gaps of one scheme generally differ.

\begin{proposition}[Gap opacity]\label{prop:opacity}
Let $\Mod$ be the classical or quantum circuit model and let $\{\Pi_\lambda\}$ be a family of schemes for which recovering a valid secret key from a public key is an NP search problem, with $\Copt$ measured for key recovery. If there are a function $h(\lambda)=\omega(\log\lambda)$ and a time $t$ such that $G_{\Pi_\lambda}(t)\le\kappa_\lambda(t)-h(\lambda)$ for all sufficiently large $\lambda$, then P and NP are distinct.
\end{proposition}

\begin{IEEEproof}
By Proposition~\ref{prop:basic}(iii) the hypothesis is equivalent to $\kappa^\ast(\Pi_\lambda)\ge h(\lambda)$. Suppose $\mathrm{P}=\mathrm{NP}$. The language of pairs $(pk,u)$ such that some valid secret key for $pk$ has prefix $u$ lies in NP, hence in P, and extending $u$ one bit at a time computes a valid key in time polynomial in $\lambda$. Converting this algorithm into a circuit family, which quantum circuits can simulate with polynomial overhead, yields key-recovery circuits of size $\mathrm{poly}(\lambda)$ and advantage one. Then $\kappa^\ast(\Pi_\lambda)=O(\log\lambda)$, contradicting $h(\lambda)=\omega(\log\lambda)$.
\end{IEEEproof}

Proposition~\ref{prop:opacity} follows directly from the classical observation that computational cryptography presupposes that P and NP are distinct. Its scope is limited to certified upper bounds on the gap strong enough to imply superpolynomial key-recovery hardness, and it says nothing about whether the gap is large. At a fixed parameter set the obstacle takes a concrete form: certifying $G_\Pi(t)\le g$ means proving that every key-recovery circuit has normalized cost at least $2^{\kappa(t)-g}$, while the strongest known lower bounds for explicit functions in general Boolean circuits are linear in the input length, about $3.1n$~\cite{li2022circuit}. The remainder of this section therefore treats the gap statistically, and the one rigorous tool that applies is the reduction, which relates the gaps of different problems.

\begin{proposition}[Gap transfer]\label{prop:transfer}
Let $P$ be a computational problem with optimal and known costs defined as above. Suppose that (a) every algorithm against $\Pi$ of normalized cost $c$ yields an algorithm for $P$ of normalized cost at most $rc$, and (b) $\Ckn(\Pi,t)\le r'\,\Ckn(P,t)$ for every $t$. Then $G_\Pi(t)\le G_P(t)+\log_2(rr')$ for every $t$.
\end{proposition}

\begin{IEEEproof}
For every $\xi>0$ some $A$ against $\Pi$ has $c_\Pi(A)\le\Copt(\Pi)+\xi$, and (a) turns it into an algorithm for $P$ of normalized cost at most $r(\Copt(\Pi)+\xi)$. Letting $\xi\to0$ gives $\Copt(P)\le r\,\Copt(\Pi)$. Combining with (b),
\begin{equation}
G_\Pi(t)\le\log_2\frac{r'\,\Ckn(P,t)}{\Copt(P)/r}=G_P(t)+\log_2(rr').
\end{equation}
\end{IEEEproof}

Condition (b) is usually immediate, because an algorithm for the underlying problem breaks the scheme built on it, as solving LWE breaks Regev's encryption~\cite{regev2009lattices}. The substance of the proposition lies in (a) and in the size of $\log_2 r$. A tight reduction to a problem that has absorbed decades of cryptanalysis caps the gap of a new scheme at the gap of that problem plus a few bits, so that scrutiny of one problem becomes confidence in many schemes; the companion papers of the November release improve this transfer for unstructured lattices~\cite{anthropic2026formal}. Read the other way, the proposition shows a cost of concentration, because when many schemes reduce to one problem, a discovery against that problem moves all of their gaps at once; Section~\ref{sec:principles} takes up this issue under diversity.

\subsection{Dynamics of Discovery}
\label{sec:dynamics}
A breach requires that an attack within the adversary's budget become available, that the adversary execute it, and that the execution succeed against a target, and of these events discovery affects only the first. We call an algorithm available at time $t$ if the adversary can construct it at $t$, so that available algorithms are closed under the adversary's own compositions, and in this subsection we consider games whose advantage is a success probability, such as key recovery. The following lemma ties availability to success.

\begin{lemma}[Availability and success]\label{lem:avail}
Fix an execution budget $\Be$ per target and $\varepsilon\in(0,1)$. (a) Suppose an available attack has cost $s$, that its success can be verified within that cost, and that on a fixed target each execution succeeds with conditional probability at least $p$ given the outcomes of earlier executions, where $s/p\le\Be/(1+\ln(1/\varepsilon))$. Then repeated execution within budget $\Be$ breaches that target with probability at least $1-\varepsilon$. (b) If every available algorithm has normalized cost greater than $\Be/\varepsilon$, then every execution within budget $\Be$ breaches a target drawn from the key-generation distribution with probability less than $\varepsilon$.
\end{lemma}

\begin{IEEEproof}
(a) The budget allows $k=\lfloor\Be/s\rfloor\ge\Be/s-1$ executions. By the chain rule and the conditional bound, all of them fail with probability at most $(1-p)^k\le e^{-kp}\le e^{p-\Be p/s}\le e^{1-\Be p/s}\le\varepsilon$, where the last step uses $\Be p/s\ge1+\ln(1/\varepsilon)$. (b) An execution within budget $\Be$ is itself an available algorithm of cost at most $\Be$ and normalized cost above $\Be/\varepsilon$, so its advantage, which is its success probability on a target drawn from the key-generation distribution, is below $\varepsilon$.
\end{IEEEproof}

The condition in (a) concerns a fixed target and is stronger than a bound on the advantage, which averages over keys: an attack that works only on a few weak keys has positive advantage, yet repeating it on any other key achieves nothing. It holds with $p$ equal to the advantage when success does not depend on the target, as for random self-reducible problems such as discrete logarithms in a fixed group once each execution rerandomizes the instance. Write $R(T;B)$ for the probability that an attack of normalized cost at most $B$ is available by time $T$, $R_{\mathrm{u}}(T;B)\le R(T;B)$ for the same probability restricted to attacks that satisfy the condition of (a) on every target with $s/p\le B$, and $\eta$ for the probability that the adversary executes an attack once one is available. With $B_{\mathrm{lo}}=\Be/(1+\ln(1/\varepsilon))$ and $B_{\mathrm{hi}}=\Be/\varepsilon$, Lemma~\ref{lem:avail} brackets the probability of a breach by $T$ of a target drawn from the key-generation distribution:
\begin{equation}\label{eq:sandwich}
(1-\varepsilon)\,\eta\,R_{\mathrm{u}}(T;B_{\mathrm{lo}})\le\Pr[\text{breach by }T]\le R(T;B_{\mathrm{hi}})+\varepsilon.
\end{equation}
The two thresholds differ by $\log_2(B_{\mathrm{hi}}/B_{\mathrm{lo}})=\log_2((1+\ln(1/\varepsilon))/\varepsilon)$ bits, which is about 13 bits for $\varepsilon=2^{-10}$. When success does not depend on the target, $R_{\mathrm{u}}$ and $R$ coincide, and availability then determines breach risk up to this fixed shift of the margin and the behavioral factor $\eta$. The rest of this section works with availability.

We model the defender's uncertainty on a probability space $(\Omega,\Sigma,\Pr)$, on which the optimal cost $\Copt$ is a random variable. Fix a threshold $B<C_0=\Ckn(\Pi,0)$ with margin $m=\log_2(C_0/B)>0$. A discovery process is a non-increasing, right-continuous path $c(t)$, the normalized cost of the best attack available to the adversary at time $t$, with $c(0)=C_0$ and $c(t)\ge\Copt$ for all $t$. It may encode any mechanism, whether faster search, larger steps, or methods outside the conventional repertoire. Its availability time is $\tau=\inf\{t\ge0:c(t)\le B\}$, and $R(T)=\Pr[\tau\le T]$.

\begin{definition}[Epistemic ceiling and confidence premium]
The epistemic ceiling of $\Pi$ at margin $m$ is $\pi_m=\Pr[G_\Pi(0)\ge m]=\Pr[\Copt\le B]$, and the confidence premium at horizon $T$ is $\Delta(T)=\pi_m-R(T)$.
\end{definition}

The three central quantities of the paper therefore have different units. The discovery gap is measured in bits, $\pi_m$ and $\Delta(T)$ are probabilities, and the security level $\kappa_\delta(T)$ of Corollary~\ref{cor:dasl} below is again measured in bits but is attached to a horizon and a confidence level.

\begin{theorem}[Epistemic ceiling]\label{thm:ceiling}
(i) For every discovery process and every horizon $T$, $R(T)\le\pi_m$, so that $\Delta(T)\ge0$. (ii) If $(c_j)$ is a sequence of discovery processes that is complete in the limit, in the sense that $\Pr[\tau_j\le T\mid\Copt<B]\to1$, then $\liminf_jR_j(T)\ge\Pr[\Copt<B]$ and hence $\limsup_j\Delta_j(T)\le\Pr[\Copt=B]$; if also $\Pr[\tau_j\le T\mid\Copt\le B]\to1$, then $\Delta_j(T)\to0$. (iii) If $\tau<\infty$ almost surely on $\{\Copt<B\}$, the time-compressed processes $c_\alpha(t)=c(\alpha t)$ have $R_\alpha(T)$ non-decreasing in $\alpha$ and are complete in the limit as $\alpha\to\infty$.
\end{theorem}

\begin{IEEEproof}
(i) On $\{\tau\le T\}$, right-continuity yields $c(\tau)\le B$, hence $\Copt\le B$, which is the event $G_\Pi(0)=\log_2(C_0/\Copt)\ge m$. (ii) If $\Pr[\Copt<B]=0$ the first claim is trivial. Otherwise $R_j(T)\ge\Pr[\tau_j\le T,\,\Copt<B]=\Pr[\Copt<B]\Pr[\tau_j\le T\mid\Copt<B]$, which tends to $\Pr[\Copt<B]$, and $\pi_m-\Pr[\Copt<B]=\Pr[\Copt=B]$. Under the stronger condition the same argument with $\{\Copt\le B\}$ in place of $\{\Copt<B\}$ gives $\liminf_jR_j(T)\ge\pi_m$, which together with (i) yields $\Delta_j(T)\to0$; if $\pi_m=0$ there is nothing to prove. (iii) The compressed process has availability time $\tau/\alpha$, and the events $\{\tau\le\alpha T\}$ increase with $\alpha$. Their union over integer $\alpha$ is $\{\tau<\infty\}$, which has conditional probability one given $\Copt<B$, and continuity of probability from below gives completeness in the limit.
\end{IEEEproof}

Part (i) of Theorem~\ref{thm:ceiling} holds whatever the mechanism by which AI changes discovery. True hardness is a fixed mathematical fact, and the ceiling $\pi_m$ expresses the defender's uncertainty about it, so it depends on the defender's epistemic model but not on the speed or the means of discovery. The confidence premium is the part of $\pi_m$ not yet realized because no within-budget attack has been found; under slow discovery it may account for most of a scheme's credibility, and part (ii) shows that discovery processes that are complete in the limit turn it into realized risk, entirely unless the defender's distribution places mass exactly at $\Copt=B$ and attacks of exactly that cost are never found. This is how AI can change the security of deployed systems while cryptographic hardness itself stays as it was. Time compression, treated in part (iii), is the simplest such sequence.

To quantify the conversion we adopt a compound Poisson model that separates three ways in which AI can change discovery. \emph{Acceleration} multiplies the intensity of the conventional discovery stream by $\alpha\ge1$. \emph{Amplification} replaces the law $F$ of the bits removed per discovery by a law $F_\gamma$ that stochastically dominates it, for instance by scaling each jump by $\gamma\ge1$. \emph{Exploration} adds an independent stream of discoveries from methods that conventional cryptanalysis does not search, with cumulative intensity $\Lambda_E(t)$ and jump law $H$. Formally, $N_\alpha$ is a Poisson process with cumulative intensity $\alpha\Lambda(t)=\alpha\int_0^t\rho(u)\,du$, $N_E$ is an independent Poisson process with cumulative intensity $\Lambda_E(t)$, the jumps $J_i\sim F_\gamma$ and $K_j\sim H$ are independent of one another and of both processes, and
\begin{equation}\label{eq:model}
\begin{aligned}
L(t)&=\sum_{i\le N_\alpha(t)}J_i+\sum_{j\le N_E(t)}K_j,\\
\log_2c(t)&=\kappa_0-\min\{L(t),G\},
\end{aligned}
\end{equation}
with $\kappa_0=\log_2C_0$ and $G=G_\Pi(0)$, so that no discovery crosses the optimum. The case $\gamma=1$, $\Lambda_E=0$ is pure acceleration, which for constant $\rho$ coincides with time compression. We write $D(T)=\Pr[L(T)\ge m]$ for the discovery factor and $\kappa(T)=\kappa_0-\min\{L(T),G\}$ for the security level at time $T$. Each parameter has a direct reading: $\rho$ is the base rate of improvements, $\alpha$, $\gamma$, and $\Lambda_E$ measure the three effects of AI, and when conventional jumps have mean $\beta$ the ratio $m/\beta$ counts how many typical discoveries the margin can absorb.

\begin{theorem}[Discovery-limited risk]\label{thm:poisson}
In the model \eqref{eq:model}, for every margin $m>0$ and horizon $T$: (a) if $G$ is independent of the discovery process, then $R(T)=\pi_m D(T)$; without independence, $\max\{0,\pi_m+D(T)-1\}\le R(T)\le\min\{\pi_m,D(T)\}$, and $R(T)\ge\pi_mD(T)$ whenever the events $\{G\ge m\}$ and $\{L(T)\ge m\}$ are positively correlated; (b) $D(T)$ is non-decreasing in $\alpha$, in $\gamma$ with respect to stochastic order, and in $\Lambda_E$; (c) if $\Lambda_E=0$, $F_\gamma$ is exponential with mean $\gamma\beta$, and $\alpha\Lambda(T)\le m/(\gamma\beta)$, then
\begin{equation}\label{eq:chernoff}
D(T)\le\exp[-(\sqrt{m/(\gamma\beta)}-\sqrt{\alpha\Lambda(T)})^2];
\end{equation}
(d) for all jump laws, $D(T)\ge1-\exp(-\alpha\Lambda(T)p_m-\Lambda_E(T)q_m)$, where $p_m=\Pr[J_1\ge m]$ and $q_m=\Pr[K_1\ge m]$.
\end{theorem}

\begin{IEEEproof}
(a) Because $\min\{L(t),G\}$ is non-decreasing in $t$, an attack within the threshold is available by $T$ exactly when $L(T)\ge m$ and $G\ge m$. Independence factorizes the probability; in general the Fr\'echet bounds for the intersection of two events apply, and positive correlation means by definition that the intersection has probability at least the product. (b) Each parameter can be raised by a coupling that only adds to $L(T)$ pathwise: raising $\alpha$ superposes an independent Poisson stream of cumulative intensity $(\alpha'-\alpha)\Lambda$, raising $\gamma$ replaces each $J_i=F_\gamma^{-1}(U_i)$ by $F_{\gamma'}^{-1}(U_i)\ge J_i$ for the same uniform $U_i$, and raising $\Lambda_E$ superposes further exploration arrivals. (c) Conditioning on $N_\alpha(T)$ gives $\mathbb{E}[e^{\theta L(T)}]=\exp(\alpha\Lambda(T)(\varphi(\theta)-1))$ with $\varphi(\theta)=(1-\gamma\beta\theta)^{-1}$ for $0\le\theta<1/(\gamma\beta)$, and Markov's inequality yields $D(T)\le\exp(-\theta m+\alpha\Lambda(T)\gamma\beta\theta/(1-\gamma\beta\theta))$. If $\Lambda(T)=0$ the claim is trivial. Otherwise set $s=(\alpha\Lambda(T)\gamma\beta/m)^{1/2}\in(0,1]$ and $\theta=(1-s)/(\gamma\beta)$; the exponent becomes $-m/(\gamma\beta)+2(\alpha\Lambda(T)m/(\gamma\beta))^{1/2}-\alpha\Lambda(T)$, which is the exponent in \eqref{eq:chernoff}. (d) By thinning and superposition, the discoveries of either stream that remove at least $m$ bits on their own form a Poisson process of cumulative intensity $\alpha\Lambda(T)p_m+\Lambda_E(T)q_m$, and any one of them gives $L(T)\ge m$.
\end{IEEEproof}

\begin{corollary}[Discovery-aware security level]\label{cor:dasl}
Suppose $F_\gamma$ is exponential with mean $\gamma\beta$, let $\delta\in(0,1)$, and define
\begin{equation}\label{eq:dasl}
\kappa_\delta(T)=\kappa_0-\gamma\beta(\sqrt{\alpha\Lambda(T)}+\sqrt{\ln(1/\delta)})^2.
\end{equation}
Then (i) $\Pr[\kappa(T)<\kappa_\delta(T)]\le\delta+1-e^{-\Lambda_E(T)}$, where the second term vanishes without exploration; (ii) if $\Lambda_E=0$, $\rho$ is constant, and $m/(\gamma\beta)\ge\ln(1/\delta)$, then $R(T)\le\delta$ for every $T\le T_\delta=(\sqrt{m/(\gamma\beta)}-\sqrt{\ln(1/\delta)})^2/(\alpha\rho)$, and $R(T)\le\delta\pi_m$ when $G$ is independent of the discovery process; (iii) under pure acceleration with constant $\rho$, $R(T)$ depends on $\alpha$ and $T$ only through $\alpha T$, provided that, conditionally on $G$, the discovery process is a compound Poisson process with constant intensity proportional to $\alpha$ and a jump law that depends on neither $\alpha$ nor $T$, as it is when $G$ is independent of the discovery process.
\end{corollary}

\begin{IEEEproof}
(i) Let $x=\gamma\beta(\sqrt{\alpha\Lambda(T)}+\sqrt{\ln(1/\delta)})^2$, so $x/(\gamma\beta)\ge\alpha\Lambda(T)$. The event $\kappa(T)<\kappa_0-x$ forces $L(T)>x$. Without an exploration arrival by $T$, $L(T)$ is the conventional sum, which exceeds $x$ with probability at most $\delta$ by Theorem~\ref{thm:poisson}(c) applied with margin $x$; an exploration arrival occurs with probability $1-e^{-\Lambda_E(T)}$. (ii) For $T\le T_\delta$ we have $\sqrt{\alpha\rho T}\le\sqrt{m/(\gamma\beta)}-\sqrt{\ln(1/\delta)}$, so the exponent in \eqref{eq:chernoff} is at most $-\ln(1/\delta)$ and $D(T)\le\delta$; Theorem~\ref{thm:poisson}(a) gives both bounds. (iii) Conditionally on $G$, the law of $L(T)$ then depends on $\alpha$ and $T$ only through $\alpha T$, and so does $\Pr[L(T)\ge m\mid G]$. Since $R(T)=\mathbb{E}[\mathbf{1}\{G\ge m\}\Pr[L(T)\ge m\mid G]]$, the same holds for $R(T)$.
\end{IEEEproof}

\begin{figure*}[!t]
\centering
\includegraphics[width=\textwidth]{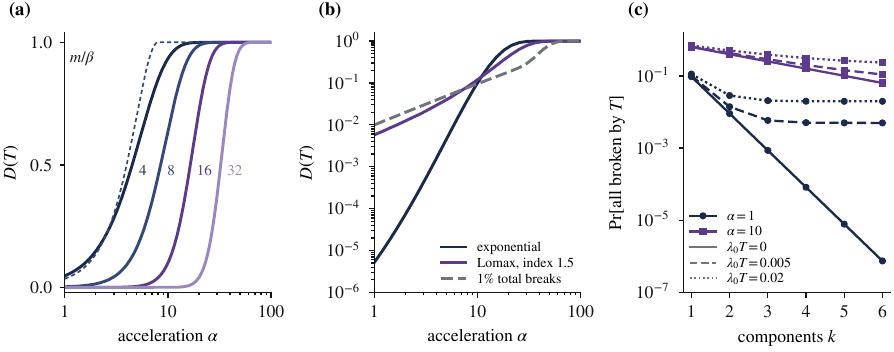}
\caption{Model-based analysis. (a) Discovery factor under pure acceleration with $\Lambda(T)=1$ at $\alpha=1$, labeled by $m/\beta$; dashed: bound \eqref{eq:chernoff} for $m/\beta=8$. (b) Sensitivity to the jump law at equal mean jump; parameters in Section~\ref{sec:sensitivity}. (c) Robust hybrids in the equality case of Proposition~\ref{prop:diversity} with $\lambda_iT=0.1$.}
\label{fig:risk}
\end{figure*}

The three effects act on a security level in different ways. Acceleration enters through the expected number of discoveries $\alpha\Lambda(T)$, so protection horizons shrink in inverse proportion to $\alpha$, while amplification rescales the unit of the margin, since scaling every conventional jump by $\gamma$ is equivalent to dividing the margin by $\gamma$. Inverting (ii), a horizon $T$ at tolerance $\delta$ requires $m\ge\gamma\beta(\sqrt{\alpha\rho T}+\sqrt{\ln(1/\delta)})^2$, which grows linearly in $\gamma$ and, once $\alpha\rho T$ dominates, in $\alpha$. Only acceleration amounts to time compression. Exploration adds to the failure probability in (i) a term independent of the margin, and by Theorem~\ref{thm:poisson}(d) its risk grows with $\Lambda_E(T)q_m$ whenever a single new method can remove the whole margin, as in the historical breaks of Section~\ref{sec:evolution}; if $q_m$ stays bounded below as $m$ grows, a larger margin does not help, and diversity (Section~\ref{sec:principles}) is the remaining defense. Fig.~\ref{fig:risk}(a) shows how quickly the discovery factor rises under acceleration alone.

\subsection{Historical Evidence and Sensitivity Analysis}
\label{sec:sensitivity}
Of all the modeling choices, the jump law has the largest influence on the conclusions above. Table~\ref{tab:jumps} lists the change in known attack cost caused by several well-documented discoveries, measured at the parameters they affected, and the entries fall into three regimes. Optimization-scale jumps remove a few bits, as for seven-round AES. Structural jumps remove tens of bits, and for HAWK the loss grows with the parameter set because the attack lowers the dimension in which lattice reduction must operate. Total breaks remove the entire margin: the second-round level-1 parameters of Rainbow and the level-1 parameters of SIKE fell to computations of a weekend on a laptop and of minutes on a single core, and discrete logarithms in small characteristic moved to a different asymptotic class. A handful of selected cases shows which jump sizes occur but cannot estimate their frequencies. It does show that jumps comparable to the whole margin happen, whereas an exponential law with a mean of a few bits gives them probability of order $e^{-m/\beta}$; whenever such jumps have non-negligible probability, Theorem~\ref{thm:poisson}(d) governs the risk.

\begin{table}[!t]
\caption{Historical Jumps in Known Attack Cost}
\label{tab:jumps}
\centering
\footnotesize
\begin{tabularx}{\columnwidth}{@{}>{\raggedright\arraybackslash}p{3.0cm}L>{\raggedright\arraybackslash}p{1.6cm}@{}}
\toprule
Target & Effect of the discovery & Regime \\
\midrule
AES-128, 7 rounds, 2026~\cite{nasr2026aes} & $-7.6$ to $-9.7$ bits & Optimization \\
HAWK-512 and -1024, 2026~\cite{straznickas2026hawk} & $-42$ and $-106$ bits & Structural \\
Rainbow SL1, round 2, 2022~\cite{beullens2022breaking} & Key recovery in 53 h on a laptop & Total break \\
SIKEp434, 2023~\cite{castryck2023efficient} & Key recovery in 10 min on one core & Total break \\
Discrete logarithm, small characteristic, 2014~\cite{barbulescu2014heuristic} & Quasi-polynomial (heuristic) & Class change \\
\bottomrule
\end{tabularx}
\end{table}

Fig.~\ref{fig:risk}(b) therefore treats the jump law as uncertain and compares three laws with the same mean $\beta=2$ bits, at a margin of $m=32$ bits and with $\Lambda(T)=1$ at $\alpha=1$. The first is exponential with mean 2. The second is a Lomax law with shape 1.5 and scale 1, whose mean is $1/(1.5-1)=2$ and whose tail decays polynomially. The third is a mixture in which a jump removes all 128 bits of claimed security with probability 0.01 and is otherwise exponential with mean $0.72/0.99\approx0.727$, so that the overall mean is again 2. The discovery factor is computed exactly for the exponential and mixture laws, by summing Poisson-weighted Gamma tails, and by Monte Carlo simulation with $6\times10^5$ samples per point for the Lomax law. At $\alpha=1$ the two heavy-tailed laws give a discovery factor between $5\times10^{-3}$ and $10^{-2}$, roughly three orders of magnitude above the exponential law, and their risk grows linearly in $\alpha$, as Theorem~\ref{thm:poisson}(d) predicts. The ordering reverses near $\alpha=10$, beyond which many small jumps accumulate and the exponential law gives the larger value. In other words, the exponential model understates risk at moderate acceleration, where structural breaks dominate, and overstates it only when acceleration is high. Evaluations should therefore report the discovery-aware level under several jump laws, including at least one with mass at total break. The code that implements the model and produces Fig.~\ref{fig:risk} is released with the paper.

\section{The AI-Augmented Adversary Model}
\label{sec:adversary}
The analysis so far treated discovery as an exogenous process. To reason about an attacker who conducts it, we make the discovery procedure part of the adversary.

\begin{definition}[AI-augmented adversary]
An AI-augmented adversary is a tuple $\AAI=(\mathcal{M},\mathcal{K},\mathcal{T},\mathcal{R},\mathcal{B},\mathcal{F})$ with components as in Table~\ref{tab:adversary} and budget $\mathcal{B}=(\Bd,\Be)$. A discovery procedure $\mathsf{D}$ receives the specification of $\Pi$ but no challenge instance, queries the models in $\mathcal{M}$, the knowledge base $\mathcal{K}\supseteq\mathcal{S}(t)$, and the tools in $\mathcal{T}$, receives feedback through $\mathcal{F}$, and after spending at most $\Bd$ outputs an attack $A\in\Mod$. An execution stage then runs $A$ on each of $N$ challenge instances with resources $\mathcal{R}$ and at most $\Be$ per instance.
\end{definition}

\begin{table}[!t]
\caption{Components of the AI-Augmented Adversary}
\label{tab:adversary}
\centering
\footnotesize
\begin{tabularx}{\columnwidth}{@{}c>{\raggedright\arraybackslash}p{1.65cm}L@{}}
\toprule
Symbol & Component & Instance in 2026 \\
\midrule
$\mathcal{M}$ & AI models & Frontier language models in agentic loops \\
$\mathcal{K}$ & Knowledge & Literature, specifications, prior attacks \\
$\mathcal{T}$ & Tools & Experiment harnesses, lattice reduction, proof assistants \\
$\mathcal{R}$ & Resources & Classical and quantum computation \\
$\mathcal{B}$ & Budget $(\Bd,\Be)$ & Hours to a week, about US\$$10^5$ per result \\
$\mathcal{F}$ & Feedback & Experimental confirmation or refutation of hypotheses \\
\bottomrule
\end{tabularx}
\end{table}

\begin{figure*}[!t]
\centering
\includegraphics[width=0.76\textwidth]{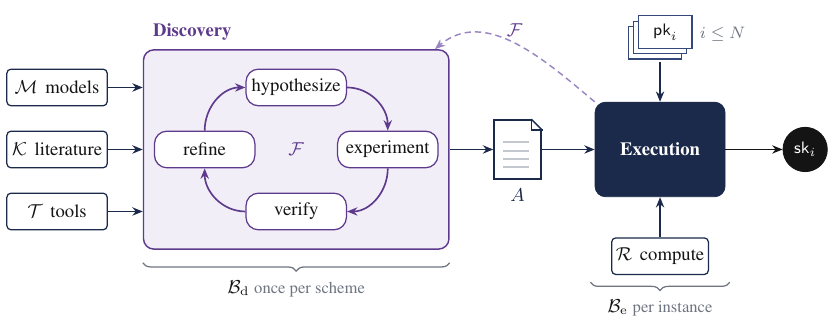}
\caption{The AI-augmented adversary: instance-independent discovery followed by per-instance execution.}
\label{fig:adversary}
\end{figure*}

The discovery stage depends on the scheme alone and never sees a challenge instance (Fig.~\ref{fig:adversary}). In this respect it resembles the free precomputation studied by Bernstein and Lange~\cite{bernstein2013nonuniform}, with the difference that its output is an algorithm, where theirs was a table. Let $\CAI(\Pi;\Bd)$ denote the least normalized cost among attacks that $\mathsf{D}$ can output within budget $\Bd$.

\begin{proposition}[Collapse and interpolation]\label{prop:collapse}
Measure discovery and execution in the cost unit of $\Mod$, and suppose $\mathsf{D}$ can output any attack in $\mathcal{S}(t)$ within some budget $b_0$. Then (i) the composition of the two stages is an algorithm in $\Mod$, so if both stages run in classical or quantum polynomial time, so does $\AAI$, and every reduction-based proof against such adversaries applies to it unchanged; (ii) for every $\Bd\ge b_0$, $\Copt(\Pi)\le\CAI(\Pi;\Bd)\le\Ckn(\Pi,t)$, so the adversary's private gap $G_{\mathrm{AI}}(\Bd)=\log_2(\Ckn(\Pi,t)/\CAI(\Pi;\Bd))$ lies in $[0,G_\Pi(t)]$, and $\CAI(\Pi;\Bd)$ is non-increasing in $\Bd$; (iii) if $\Mod$ is the Boolean circuit model and $\mathcal{T}$ contains a circuit enumerator and an exact evaluator of the advantage at fixed parameters, there is a finite budget $B^\ast$ with $\CAI(\Pi;B^\ast)=\Copt(\Pi)$; (iv) if the game's advantage is a success probability and the attack attaining $\CAI(\Pi;\Bd)$ satisfies the condition of Lemma~\ref{lem:avail}(a) on every target with $p$ equal to its advantage, then breaching each of $N$ targets with probability at least $1-\varepsilon$ costs at most $\Bd+N(1+\ln(1/\varepsilon))\CAI(\Pi;\Bd)$ in total, that is, at most $\Bd/N+(1+\ln(1/\varepsilon))\CAI(\Pi;\Bd)$ per target.
\end{proposition}

\begin{IEEEproof}
(i) Running $\mathsf{D}$ and then evaluating its output is a single algorithm whose cost is the sum of the stage costs plus the overhead of evaluating a circuit given as data, which is polynomial in its size. (ii) Every output of $\mathsf{D}$ lies in $\Mod$, which gives the lower bound; for $\Bd\ge b_0$, returning the best attack in $\mathcal{S}(t)$ is within budget, which gives the upper bound and hence $G_{\mathrm{AI}}(\Bd)\ge0$; the upper end of the range follows from the lower bound; and a larger budget admits every strategy of a smaller one. (iii) By Proposition~\ref{prop:basic}(iv), $\Copt(\Pi)$ is attained by a circuit of size at most $s_0$. At a fixed parameter set the key space and the random coins of the game are finite, so the evaluator in $\mathcal{T}$ computes the advantage of any circuit exactly. Enumerating every circuit of size at most $s_0$ and computing its normalized cost therefore yields an optimal attack after finitely many steps, whose total cost is $B^\ast$. (iv) The discovery budget is spent once. By Lemma~\ref{lem:avail}(a) with $p$ equal to the advantage, so that $s/p=\CAI(\Pi;\Bd)$, an execution budget of $(1+\ln(1/\varepsilon))\CAI(\Pi;\Bd)$ per target suffices for success probability at least $1-\varepsilon$ on that target.
\end{IEEEproof}

Part (i) answers the objection that standard models already cover AI adversaries: they do, and the present framework leaves every reduction-based proof as it was. Parts (ii) to (iv) concern what the standard model leaves implicit. The private gap $G_{\mathrm{AI}}(\Bd)$ measures what the attacker knows and the defender does not, and its size depends on how efficiently $\mathcal{M}$, $\mathcal{T}$, and $\mathcal{F}$ turn the discovery budget into new attacks, which is the efficiency AI improves. By part (iii), given exhaustive search tools only the budget separates a realized adversary from the optimum, so non-uniform security in the circuit model can be read as security against a perfect discoverer. Part (iv) explains why discovery pays against widely deployed standards: the HAWK and AES results each cost on the order of US\$$10^5$ in model usage~\cite{anthropic2026blog}, which is negligible beside the aggregate execution cost it can unlock, since one attack algorithm applies to every deployment of the scheme it breaks. Defenders can instantiate the same tuple, and the 2026 campaigns were exercises of this kind; but only defenders are expected to publish, so the acceleration relevant to a deployed scheme is that of the fastest party willing to keep its results private.

\section{Design Principles}
\label{sec:principles}
\begin{figure}[!t]
\centering
\includegraphics[width=0.58\columnwidth]{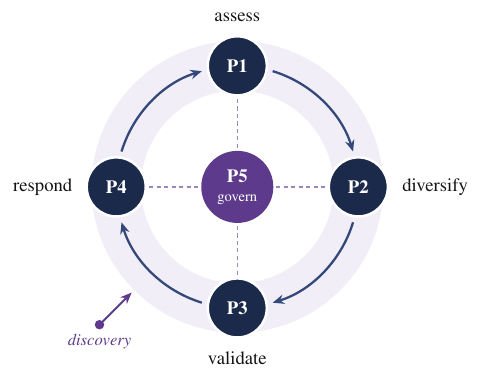}
\caption{The Post-AI cryptographic lifecycle.}
\label{fig:lifecycle}
\end{figure}

Some of the principles below have been proposed before: agility is the subject of NIST guidance~\cite{barker2026agility}, and the CIRG recommends both agility and diversity of assumptions~\cite{cirg2026}. Sections~\ref{sec:gap} and~\ref{sec:adversary} give them a common rationale and a way to quantify each one, and Fig.~\ref{fig:lifecycle} arranges them as a lifecycle.

Discovery-aware security (P1) asks that a security level be stated together with the horizon and the discovery assumptions under which it holds. Corollary~\ref{cor:dasl} supplies the form: an evaluation reports $\kappa_\delta(T)$ for the intended service life and a stated acceleration, in place of the current bit security $\kappa_0$. In practice this favors the highest security level an application can bear, as the CIRG recommends~\cite{cirg2026}, and it means treating a margin as something that is used up over time.

Mathematical diversity (P2) reduces risk only to the extent that components fail independently, and AI-driven discovery does the most damage when it finds structure shared by many schemes. The following result formalizes this for robust combiners, which remain secure as long as any one component is secure~\cite{giacon2018kem}.

\begin{proposition}[Common-cause ceiling]\label{prop:diversity}
Let a hybrid combine $k$ components through a robust combiner. Suppose component $i$ is broken by time $T$ if either an idiosyncratic discovery, arriving at rate $\alpha\lambda_i$, or a common-cause discovery affecting all components, arriving at rate $\alpha\lambda_0$, occurs by $T$, all arrivals being independent. With $q_j=1-e^{-\alpha\lambda_jT}$,
\begin{equation}
\Pr[\text{hybrid broken by }T]\le q_0+(1-q_0)\prod_{i=1}^{k}q_i,
\end{equation}
with equality when breaking every component breaks the hybrid. In that case the probability is at least $q_0$ for every $k$.
\end{proposition}

\begin{IEEEproof}
Robustness means the hybrid can be broken only if every component is. Writing $E_0$ for the common-cause event and $E_i$ for the idiosyncratic ones, all components are broken exactly on $\bigcap_{i}(E_0\cup E_i)=E_0\cup\bigcap_iE_i$, whose probability is $q_0+(1-q_0)\prod_iq_i$ by independence. The inequality follows, equality holds under the stated condition, and the first term gives the floor $q_0$.
\end{IEEEproof}

Without a common cause the bound decays geometrically in $k$. The floor requires the equality condition, which holds when the hybrid key is derived from all component keys; under it a common cause makes the break probability level off at $q_0=1-e^{-\alpha\lambda_0T}$ whatever the number of components, and acceleration raises the floor (Fig.~\ref{fig:risk}(c)). For such hybrids the floor also limits what margins can do against exploration, because a new method that removes the whole margin of one component acts as a common cause for every component sharing its structure. What counts for diversity is the amount of shared structure, and the number of schemes says little about it. Two module-lattice schemes over the same power-of-two cyclotomic ring are exposed to the kind of common cause that the November quantum algorithms exploit, whereas pairing a structured-lattice scheme with one built on unstructured lattices, codes, or hash functions lowers $\lambda_0$. Proposition~\ref{prop:diversity} thus gives quantitative content to the advice to combine schemes based on different mathematical foundations~\cite{cirg2026}.

Continuous cryptographic validation (P3) responds to a mismatch in timing, since standards are evaluated in rounds while discovery now proceeds continuously. Validation has to become a standing activity in which AI-driven campaigns, expert review, and formal verification feed back into the margins of P1, and its capacity is often the limiting factor: if claimed results arrive at rate $\rho$ and are validated at rate $\mu$, the backlog is stable only when $\rho<\mu$, and in the M/M/1 approximation the mean number of claims awaiting or under validation, $\rho/(\mu-\rho)$, grows without bound as $\rho$ approaches $\mu$. The AES result and the machine-checked lattice release sit at the two ends of this range, and mechanized verification is what lets validation keep pace with discovery.

Break-resilient architecture (P4) means building systems so that the failure of one assumption limits damage and permits rapid migration. Mosca framed quantum risk through the shelf life $X$ of protected data, the migration time $Y$, and the time until a capable quantum computer exists~\cite{mosca2018cybersecurity}, and the discovery-aware analogue follows from Corollary~\ref{cor:dasl}(iii). Under pure acceleration with a constant discovery rate, and under the condition on the joint law of the gap and the discovery process stated there, the probability that a within-budget attack becomes available during the exposure window is $R(X+Y)$, which depends on discovery speed and exposure only through $\alpha(X+Y)$, and \eqref{eq:sandwich} converts it into breach risk. In that setting a doubling of discovery speed is exactly offset by halving the exposure window. Migration time belongs among the security parameters alongside key length, and agility mechanisms that shorten $Y$~\cite{barker2026agility}, together with hybrids that keep a system secure while one component is replaced, translate directly into margin.

Cryptanalytic discovery governance (P5) starts from the observation that, when discovery is fast and capability is concentrated in a few organizations, the way findings are disclosed becomes part of the security of the systems they affect. The 2026 releases suggest a workable practice: the HAWK attack was shared with its designers in June and disclosed to the NIST forum at publication~\cite{anthropic2026blog}, and the lattice results reached independent cryptographers two weeks before release~\cite{cirg2026}. Governance can add independent validation before public claims, staged disclosure for findings that touch deployed standards, and publication of negative results with the effort spent on them.

\section{Security Evaluation Framework}
\label{sec:eval}
Each principle calls for quantities that an evaluation can report and a standard can require. Table~\ref{tab:metrics} collects them, and most follow directly from the results above.

\begin{table}[!t]
\caption{Discovery-Aware Evaluation Metrics}
\label{tab:metrics}
\centering
\footnotesize
\begin{tabularx}{\columnwidth}{@{}c L >{\raggedright\arraybackslash}p{1.7cm}@{}}
\toprule
Metric & Meaning & Principle \\
\midrule
$\kappa_\delta(T)$ & Model-dependent security level over horizon $T$, with confidence $1-\delta$ in the absence of exploration (Corollary~\ref{cor:dasl}) & P1 \\
$\rho,\ \alpha$ & Base discovery rate and its acceleration & P1, P3 \\
$\gamma,\ \Lambda_E$ & Amplification of jumps and intensity of exploration (Theorem~\ref{thm:poisson}) & P1, P2 \\
$p_m,\ q_m$ & Probability that one discovery removes the margin & P1, P2 \\
$\lambda_0$ & Rate of common-cause discoveries (Proposition~\ref{prop:diversity}) & P2 \\
$\mu$ & Validation throughput & P3 \\
$X+Y$ & Exposure window, shelf life plus migration time & P4 \\
$W$ & Effort behind a negative result (Proposition~\ref{prop:effort}) & P5 \\
\bottomrule
\end{tabularx}
\end{table}

The discovery parameters cannot be observed directly, but they can be estimated. Histories of published attack costs, of the kind summarized in Table~\ref{tab:jumps}, record rates and jump sizes under human-paced discovery; controlled AI campaigns against the same targets, with recorded effort, measure $\alpha$, and comparing the sizes of their findings with the historical ones measures $\gamma$. Exploration shows up as findings in method classes absent from the historical record, whose share among validated AI results gives a first estimate of $\Lambda_E$ and $q_m$. Benchmarks built on scaled-down variants of real primitives, as in CryptanalysisBench~\cite{fluri2026cryptanalysisbench}, make jump sizes observable where full-scale attacks cannot be run. A report that an AI campaign found no improvement is evidence of security only in proportion to the effort behind it, as the following proposition makes precise.

\begin{proposition}[Effort-aware evidence]\label{prop:effort}
Suppose improvements against $\Pi$ arrive as a Poisson process in units of discovery effort with unknown rate $\theta$, and the prior on $\theta$ is a Gamma distribution with shape $a$ and rate $b$. If a campaign of effort $W$ finds no improvement, the posterior is Gamma with shape $a$ and rate $b+W$, and the probability that a further effort $w$ yields at least one improvement is
\begin{equation}
1-\frac{(b+W)^{a}}{(b+W+w)^{a}}.
\end{equation}
\end{proposition}

\begin{IEEEproof}
The likelihood of no arrival during effort $W$ is $e^{-\theta W}$, so the posterior density is proportional to $\theta^{a-1}e^{-(b+W)\theta}$. The predictive probability of at least one arrival during effort $w$ is $1-\mathbb{E}[e^{-\theta w}]$, and the Laplace transform of the posterior at $w$ equals $((b+W)/(b+W+w))^a$.
\end{IEEEproof}

The update depends on the null result only through $W$, so a statement that a model failed to break a scheme, without the effort expended, leaves the posterior undetermined and should carry no weight. Reporting effort in comparable units, whether model usage, compute, or researcher time, is therefore a precondition for treating AI campaigns as evidence, and it is the formal basis for the CIRG request that frontier laboratories disclose what they tried, which systems resisted, and how much effort each received~\cite{cirg2026}.

\section{Implications for Cryptographic Standards}
\label{sec:standards}
Standardization processes carry an implicit model of discovery, in which multi-year public rounds assume that scrutiny grows roughly in proportion to elapsed time, so that survival through several rounds signals robustness. HAWK reached the third round of the NIST process for additional signatures before an AI-assisted attack led to its withdrawal, which shows that survival is an unreliable signal when the effort spent on a candidate is unknown. We see four implications for NIST and comparable bodies. First, AI-assisted cryptanalysis campaigns with recorded effort could become a documented component of each evaluation round, run by independent parties against every candidate and reported with negative results as well as positive ones. Second, parameter sets could carry explicit discovery margins in the sense of Corollary~\ref{cor:dasl} next to the usual estimates of current attack cost. Third, the portfolio of standards should be diversified in structure, as the CIRG urges for additional public-key systems even at some cost in efficiency~\cite{cirg2026}, and Proposition~\ref{prop:diversity} locates the benefit of such diversity in reduced shared structure. Fourth, status reports could state the confidence placed in each assumption beside its cost estimate, which would let implementers judge how much of a claim depends on the current state of cryptanalysis.

For protocol standards bodies such as the IETF, hybrid key establishment, algorithm identifiers that allow rapid deprecation, and negotiation that fails safely when a primitive is withdrawn are the protocol-level form of P4. Such mechanisms work only if implementations and certificate infrastructures can follow, and NIST accordingly describes crypto agility as the capability to replace and adapt algorithms in protocols, applications, software, hardware, firmware, and infrastructures while preserving security and ongoing operations~\cite{barker2026agility}. The CIRG statement explicitly recommends continuing the transition to PQC in light of the 2026 results~\cite{cirg2026}.

\section{Open Research Problems}
\label{sec:open}
Proposition~\ref{prop:opacity} rules out certifying strong bounds on the gap, although it leaves room for evidence about it. Fine-grained reductions, lower bounds in restricted settings such as generic and algebraic models, and extrapolation from families of scaled-down instances can each bound the gap against restricted classes of attack. Turning these into calibrated estimates of $\pi_m$, with uncertainty that standards bodies can act on, is the central theoretical problem of the paradigm.

Measuring the parameters of Section~\ref{sec:gap} at scale is a research program in its own right. There are no curated data sets of historical attack costs and no protocols for comparable AI campaigns, the dependence between the gap and the discovery process that Theorem~\ref{thm:poisson}(a) brackets has never been estimated, and separating amplification from exploration requires a taxonomy of cryptanalytic methods. Benchmarks must also contend with contamination, since a model may reproduce a published solution from memory, which argues for held-out and continually renewed task sets.

Verification also has to scale with discovery, since an attack costing $2^{89}$ cannot be run and a 283-page quantum algorithm cannot be checked line by line by a few reviewers in two weeks. Proof assistants address proofs~\cite{anthropic2026formal}, while validated cost models and scaled experiments must address attacks, and someone still has to confirm that formal statements say what the papers claim, a judgment the November release left to its readers.

The capability that finds attacks can also search for designs with less exploitable structure, repair flawed proofs, and tighten reductions, as the companion lattice papers do~\cite{anthropic2026formal}; whether defenders capture this advantage depends on access to frontier capability and on norms for sharing results. AI-discovered quantum algorithms raise a related need for fast and reliable resource estimation, itself increasingly assisted by AI~\cite{cirg2026}, to decide whether an asymptotic result has any consequence at deployed parameters.

Questions of governance under dual use are still open, among them thresholds for staged disclosure, the role of independent review groups, embargo norms for findings that affect deployed standards, and the handling of results by actors who may never disclose them. Theorem~\ref{thm:ceiling} suggests an organizing goal: since accelerated discovery erodes the confidence premium, governance should help defenders learn of discoveries no later than attackers do.

\section{A Call to the Cryptographic Community}
\label{sec:call}
The developments of 2026 arrived without a framework to interpret them, and public discussion has swung between alarm and dismissal. Cryptographers can treat AI systems as collaborators and as adversaries, publish the effort behind their results even when nothing is found, and make mechanized verification a normal part of cryptanalytic publication. AI laboratories can follow the coordinated disclosures of 2026, sharing findings before release and reporting negative results with the effort behind them. Standards bodies can build discovery-aware margins, structural diversity, and continuous AI-assisted evaluation into their processes, and practitioners can maintain cryptographic inventories, prefer the highest feasible security level, deploy hybrids across distinct mathematical families, and treat migration time as a security parameter. The agenda of Section~\ref{sec:open} is meant as a shared starting point.

\section{Conclusion}
\label{sec:conclusion}
This paper has argued that the security of a deployed cryptosystem depends on how quickly attacks are discovered as well as on how hard the underlying problems are, and that AI has turned the first of these into a variable. Post-AI Cryptography treats this dependence through three quantities with different units: the discovery gap counts in bits how much of a security claim discovery could still remove, the confidence premium is the difference between the probability that an attack within budget exists and the probability that one has become available, and the discovery-aware security level states in bits what holds over a given horizon at a given confidence. Faster or broader discovery turns the premium into realized risk, while the remaining risk stays capped by what the defender knows about true hardness. The argument holds even if none of the 2026 results ever affects a deployed system, since it rests only on the rate of discovery no longer being constant.

\section*{Acknowledgment}
AI tools were used to polish the text, correct grammar, improve readability.

\bibliographystyle{IEEEtran}
\bibliography{references}

@IEEEtranBSTCTL{IEEEexample:BSTcontrol,
  CTLuse_forced_etal       = "yes",
  CTLmax_names_forced_etal = "6",
  CTLnames_show_etal       = "1",
  CTLdash_repeated_names   = "no"
}

@misc{anthropic2026blog,
  author       = {{Anthropic Frontier Red Team}},
  title        = {Discovering Cryptographic Weaknesses with {Claude}},
  howpublished = {Anthropic Research, Jul. 28, 2026},
  url          = {https://www.anthropic.com/research/discovering-cryptographic-weaknesses}
}

@misc{straznickas2026hawk,
  author       = {Zygimantas Straznickas and Stephen A. Weis},
  title        = {{HAWK}-$n$ Key Recovery Reduces to {SVP} in Dimension $n/2+1$},
  howpublished = {Cryptology ePrint Archive, Paper 2026/1593},
  year         = {2026},
  url          = {https://eprint.iacr.org/2026/1593}
}

@techreport{nasr2026aes,
  author       = {Milad Nasr and Nicholas Carlini},
  title        = {Cryptanalysis of 7-Round {AES} via the Algebraic Structure of Its {S}-Box},
  institution  = {Anthropic},
  month        = jul,
  year         = {2026},
  url          = {https://anthropic.com/document/aes_mobius_bridge.pdf}
}

@techreport{anthropic2026galactic,
  author       = {{Anthropic}},
  title        = {Galactic Quasi-Polynomial Quantum Algorithms for Integral and Module Lattices},
  institution  = {Anthropic},
  month        = nov,
  year         = {2026},
  url          = {https://github.com/anthropics/formal-math/blob/main/lattices/papers/01-quasi-polynomial-quantum-algorithms.pdf}
}

@misc{anthropic2026formal,
  author       = {{Anthropic}},
  title        = {Four Papers on Lattices: A {Lean} 4 Formalization},
  howpublished = {GitHub repository anthropics/formal-math, Nov. 2026},
  url          = {https://github.com/anthropics/formal-math/tree/main/lattices}
}

@misc{cirg2026,
  author       = {{Cryptography Incident Review Group}},
  title        = {Initial Assessment of {Anthropic}'s Findings on Lattice Cryptography},
  howpublished = {Statement, Nov. 30, 2026},
  url          = {https://cirg.org/statements/1/}
}

@misc{fluri2026cryptanalysisbench,
  author       = {Lukas Fluri and Avital Shafran and Nicholas Carlini and Matthew Jagielski and Milad Nasr and Orr Dunkelman and Eyal Ronen and Florian Tram{\`e}r},
  title        = {{CryptanalysisBench}: Can {LLMs} Do Cryptanalysis?},
  howpublished = {arXiv:2607.18538},
  year         = {2026},
  doi          = {10.48550/arXiv.2607.18538},
  note         = {\doi{10.48550/arXiv.2607.18538}}
}

@inproceedings{gohr2019improving,
  author       = {Aron Gohr},
  title        = {Improving Attacks on Round-Reduced {Speck32/64} Using Deep Learning},
  booktitle    = {Advances in Cryptology -- {CRYPTO} 2019},
  series       = {LNCS},
  volume       = {11693},
  publisher    = {Springer},
  year         = {2019},
  pages        = {150--179},
  doi          = {10.1007/978-3-030-26951-7_6},
  note         = {\doi{10.1007/978-3-030-26951-7_6}}
}

@inproceedings{li2023salsapicante,
  author       = {Cathy Yuanchen Li and Jana Sot{\'a}kov{\'a} and Emily Wenger and Mohamed Malhou and Evrard Garcelon and Fran{\c{c}}ois Charton and Kristin Lauter},
  title        = {{SalsaPicante}: A Machine Learning Attack on {LWE} with Binary Secrets},
  booktitle    = {Proc. ACM SIGSAC Conf. Comput. Commun. Secur. (CCS)},
  year         = {2023},
  pages        = {2606--2620},
  doi          = {10.1145/3576915.3623076},
  note         = {\doi{10.1145/3576915.3623076}}
}

@article{fawzi2022discovering,
  author       = {Alhussein Fawzi and Matej Balog and Aja Huang and Thomas Hubert and Bernardino Romera-Paredes and Mohammadamin Barekatain and Alexander Novikov and Francisco J. R. Ruiz and Julian Schrittwieser and Grzegorz Swirszcz and David Silver and Demis Hassabis and Pushmeet Kohli},
  title        = {Discovering Faster Matrix Multiplication Algorithms with Reinforcement Learning},
  journal      = {Nature},
  volume       = {610},
  number       = {7930},
  pages        = {47--53},
  month        = oct,
  year         = {2022},
  doi          = {10.1038/s41586-022-05172-4},
  note         = {\doi{10.1038/s41586-022-05172-4}}
}

@article{romeraparedes2024mathematical,
  author       = {Bernardino Romera-Paredes and Mohammadamin Barekatain and Alexander Novikov and Matej Balog and M. Pawan Kumar and Emilien Dupont and Francisco J. R. Ruiz and Jordan S. Ellenberg and Pengming Wang and Omar Fawzi and Pushmeet Kohli and Alhussein Fawzi},
  title        = {Mathematical Discoveries from Program Search with Large Language Models},
  journal      = {Nature},
  volume       = {625},
  number       = {7995},
  pages        = {468--475},
  year         = {2024},
  doi          = {10.1038/s41586-023-06924-6},
  note         = {\doi{10.1038/s41586-023-06924-6}}
}

@inproceedings{naor2003cryptographic,
  author       = {Moni Naor},
  title        = {On Cryptographic Assumptions and Challenges},
  booktitle    = {Advances in Cryptology -- {CRYPTO} 2003},
  series       = {LNCS},
  volume       = {2729},
  publisher    = {Springer},
  year         = {2003},
  pages        = {96--109},
  doi          = {10.1007/978-3-540-45146-4_6},
  note         = {\doi{10.1007/978-3-540-45146-4_6}}
}

@inproceedings{goldwasser2016cryptographic,
  author       = {Shafi Goldwasser and Yael Tauman Kalai},
  title        = {Cryptographic Assumptions: A Position Paper},
  booktitle    = {Theory of Cryptography ({TCC} 2016-A)},
  series       = {LNCS},
  volume       = {9562},
  publisher    = {Springer},
  year         = {2016},
  pages        = {505--522},
  doi          = {10.1007/978-3-662-49096-9_21},
  note         = {\doi{10.1007/978-3-662-49096-9_21}}
}

@inproceedings{bernstein2013nonuniform,
  author       = {Daniel J. Bernstein and Tanja Lange},
  title        = {Non-Uniform Cracks in the Concrete: The Power of Free Precomputation},
  booktitle    = {Advances in Cryptology -- {ASIACRYPT} 2013},
  series       = {LNCS},
  volume       = {8270},
  publisher    = {Springer},
  year         = {2013},
  pages        = {321--340},
  doi          = {10.1007/978-3-642-42045-0_17},
  note         = {\doi{10.1007/978-3-642-42045-0_17}}
}

@inproceedings{barbulescu2014heuristic,
  author       = {Razvan Barbulescu and Pierrick Gaudry and Antoine Joux and Emmanuel Thom{\'e}},
  title        = {A Heuristic Quasi-Polynomial Algorithm for Discrete Logarithm in Finite Fields of Small Characteristic},
  booktitle    = {Advances in Cryptology -- {EUROCRYPT} 2014},
  series       = {LNCS},
  volume       = {8441},
  publisher    = {Springer},
  year         = {2014},
  pages        = {1--16},
  doi          = {10.1007/978-3-642-55220-5_1},
  note         = {\doi{10.1007/978-3-642-55220-5_1}}
}

@inproceedings{cramer2016recovering,
  author       = {Ronald Cramer and L{\'e}o Ducas and Chris Peikert and Oded Regev},
  title        = {Recovering Short Generators of Principal Ideals in Cyclotomic Rings},
  booktitle    = {Advances in Cryptology -- {EUROCRYPT} 2016},
  series       = {LNCS},
  volume       = {9666},
  publisher    = {Springer},
  year         = {2016},
  pages        = {559--585},
  doi          = {10.1007/978-3-662-49896-5_20},
  note         = {\doi{10.1007/978-3-662-49896-5_20}}
}

@inproceedings{beullens2022breaking,
  author       = {Ward Beullens},
  title        = {Breaking {Rainbow} Takes a Weekend on a Laptop},
  booktitle    = {Advances in Cryptology -- {CRYPTO} 2022},
  series       = {LNCS},
  volume       = {13508},
  publisher    = {Springer},
  year         = {2022},
  pages        = {464--479},
  doi          = {10.1007/978-3-031-15979-4_16},
  note         = {\doi{10.1007/978-3-031-15979-4_16}}
}

@inproceedings{castryck2023efficient,
  author       = {Wouter Castryck and Thomas Decru},
  title        = {An Efficient Key Recovery Attack on {SIDH}},
  booktitle    = {Advances in Cryptology -- {EUROCRYPT} 2023},
  series       = {LNCS},
  volume       = {14008},
  publisher    = {Springer},
  year         = {2023},
  pages        = {423--447},
  doi          = {10.1007/978-3-031-30589-4_15},
  note         = {\doi{10.1007/978-3-031-30589-4_15}}
}

@article{shor1997polynomial,
  author       = {Peter W. Shor},
  title        = {Polynomial-Time Algorithms for Prime Factorization and Discrete Logarithms on a Quantum Computer},
  journal      = {SIAM J. Comput.},
  volume       = {26},
  number       = {5},
  pages        = {1484--1509},
  month        = oct,
  year         = {1997},
  doi          = {10.1137/S0097539795293172},
  note         = {\doi{10.1137/S0097539795293172}}
}

@article{regev2009lattices,
  author       = {Oded Regev},
  title        = {On Lattices, Learning with Errors, Random Linear Codes, and Cryptography},
  journal      = {J. ACM},
  volume       = {56},
  number       = {6},
  pages        = {1--40},
  month        = sep,
  year         = {2009},
  doi          = {10.1145/1568318.1568324},
  note         = {\doi{10.1145/1568318.1568324}}
}

@techreport{nist2024fips203,
  author       = {{National Institute of Standards and Technology}},
  title        = {Module-Lattice-Based Key-Encapsulation Mechanism Standard},
  institution  = {NIST},
  address      = {Gaithersburg, MD, USA},
  type         = {Federal Information Processing Standards Publication},
  number       = {FIPS 203},
  month        = aug,
  year         = {2024},
  doi          = {10.6028/NIST.FIPS.203},
  note         = {\doi{10.6028/NIST.FIPS.203}}
}

@inproceedings{ducas2022hawk,
  author       = {L{\'e}o Ducas and Eamonn W. Postlethwaite and Ludo N. Pulles and Wessel van Woerden},
  title        = {{Hawk}: Module {LIP} Makes Lattice Signatures Fast, Compact and Simple},
  booktitle    = {Advances in Cryptology -- {ASIACRYPT} 2022},
  series       = {LNCS},
  volume       = {13794},
  publisher    = {Springer},
  year         = {2022},
  pages        = {65--94},
  doi          = {10.1007/978-3-031-22972-5_3},
  note         = {\doi{10.1007/978-3-031-22972-5_3}}
}

@article{mosca2018cybersecurity,
  author       = {Michele Mosca},
  title        = {Cybersecurity in an Era with Quantum Computers: Will We Be Ready?},
  journal      = {IEEE Secur. Privacy},
  volume       = {16},
  number       = {5},
  pages        = {38--41},
  month        = sep,
  year         = {2018},
  doi          = {10.1109/MSP.2018.3761723},
  note         = {\doi{10.1109/MSP.2018.3761723}}
}

@inproceedings{giacon2018kem,
  author       = {Federico Giacon and Felix Heuer and Bertram Poettering},
  title        = {{KEM} Combiners},
  booktitle    = {Public-Key Cryptography -- {PKC} 2018},
  series       = {LNCS},
  volume       = {10769},
  publisher    = {Springer},
  year         = {2018},
  pages        = {190--218},
  doi          = {10.1007/978-3-319-76578-5_7},
  note         = {\doi{10.1007/978-3-319-76578-5_7}}
}

@techreport{barker2026agility,
  author       = {Elaine Barker and Lily Chen and David Cooper and Dustin Moody and Andrew Regenscheid and Murugiah Souppaya and Bill Newhouse and Russ Housley and Sean Turner and William Barker and Karen Kent},
  title        = {Considerations for Achieving Crypto Agility: Strategies and Practices},
  institution  = {NIST},
  address      = {Gaithersburg, MD, USA},
  type         = {Cybersecurity White Paper},
  number       = {CSWP 39-upd1},
  month        = jun,
  year         = {2026},
  doi          = {10.6028/NIST.CSWP.39-upd1},
  note         = {First published Dec. 2025. \doi{10.6028/NIST.CSWP.39-upd1}}
}

@misc{lauter2024postai,
  author       = {Kristin Lauter},
  title        = {Cryptography in the ``Post-{AI}'' Era: Machine Learning Attacks on Post-Quantum Cryptography},
  howpublished = {CS Distinguished Lecture, Northwestern University, Evanston, IL, USA, Nov. 4, 2024},
  url          = {https://planitpurple.northwestern.edu/event/617428}
}

@misc{csa2026horizon,
  author       = {{Cloud Security Alliance AI Safety Initiative}},
  title        = {{AI} Cryptanalysis and the Cryptographic Assumption Horizon},
  howpublished = {CSA Research Note, Oct. 20, 2026},
  url          = {https://labs.cloudsecurityalliance.org/research/csa-research-note-ai-cryptanalysis-assumption-horizon-202610/}
}

@misc{wedderburn2026pqai,
  author       = {Kev Wedderburn},
  title        = {{PQAI} \#0: Preparing {Ethereum} for a Post-Quantum, Post-{AI} World},
  howpublished = {Ethereum Foundation Blog, Nov. 23, 2026},
  url          = {https://blog.ethereum.org/2026/11/23/pqai-0}
}

@inproceedings{li2022circuit,
  author       = {Jiatu Li and Tianqi Yang},
  title        = {$3.1n-o(n)$ Circuit Lower Bounds for Explicit Functions},
  booktitle    = {Proc. 54th Annu. ACM SIGACT Symp. Theory Comput. (STOC)},
  year         = {2022},
  pages        = {1180--1193},
  doi          = {10.1145/3519935.3519976},
  note         = {\doi{10.1145/3519935.3519976}}
}

\end{document}